\documentclass[aip,jcp,reprint]{revtex4-1}

\usepackage{amsmath,amssymb}
\usepackage{graphicx}
\usepackage{xcolor}
\usepackage{algpseudocode}

\usepackage[normalem]{ulem}

\newcommand{\deleted}[1]{}

\usepackage[hidelinks]{hyperref}

\makeatletter
\newcounter{algorithm}
\renewcommand\thealgorithm{\arabic{algorithm}}
\newcommand\fps@algorithm{tbp}
\newcommand\ftype@algorithm{8}
\newcommand\ext@algorithm{loa}
\newcommand\fnum@algorithm{\textbf{Algorithm~\thealgorithm}}
\newenvironment{algorithm}{\@float{algorithm}}{\end@float}
\makeatother

\newcommand{\hypercell}[1]{\parbox[t]{5.2cm}{\raggedright #1\strut}}

\newcommand{\dd}{\mathrm{d}}

\begin{document}

\title{Learning free-energy equations of state from energy-based diffusion models}

\author{Gerrit Gerhartz}
\email{gerhartz@thphys.uni-heidelberg.de}
\affiliation{Institute for Theoretical Physics, Heidelberg University, 69120 Heidelberg, Germany}

\author{Tristan Bereau}
\affiliation{Institute for Theoretical Physics, Heidelberg University, 69120 Heidelberg, Germany}
\affiliation{Interdisciplinary Center for Scientific Computing (IWR), Heidelberg University, 69120 Heidelberg, Germany}

\date{\today}

\begin{abstract}
Free energies determine equations of state and phase diagrams, but standard simulation methods compute them one state point at a time. We show that equilibrium configurations at a few state points of a single temperature suffice to obtain accurate free energies, all thermodynamic observables and the phase diagram across densities, temperatures and compositions. An energy-based diffusion model trained on these configurations defines, for every state point, a path from the ideal gas to the target system. Thermodynamic integration along this path, with Metropolis-adjusted Monte Carlo correctors and free-energy perturbation at both ends, is asymptotically unbiased. The quality of the model affects only the efficiency of the estimate. The correctors sample the tempered path at any temperature, so the transfer to other temperatures does not require the network to generalize.
The free energies are condensed into a smooth surface, from which all thermodynamic observables follow by automatic differentiation and phase diagrams by a convex-hull construction. For the Lennard-Jones fluid, a model trained on five state points at one temperature reproduces exact free energies in the same simulation box to about $0.01\varepsilon$ per particle above and below the training temperature, together with pressure, internal energy, thermal pressure coefficient and the critical point of the box. For a symmetric binary Lennard-Jones mixture, a model trained well above its critical points yields the full fluid phase diagram, including a critical end point, a $\lambda$ line of demixing transitions and three-phase coexistence, in agreement with grand canonical simulations and a neural density functional.
\end{abstract}

\maketitle

\begin{figure*}[t]
  \includegraphics[width=17cm]{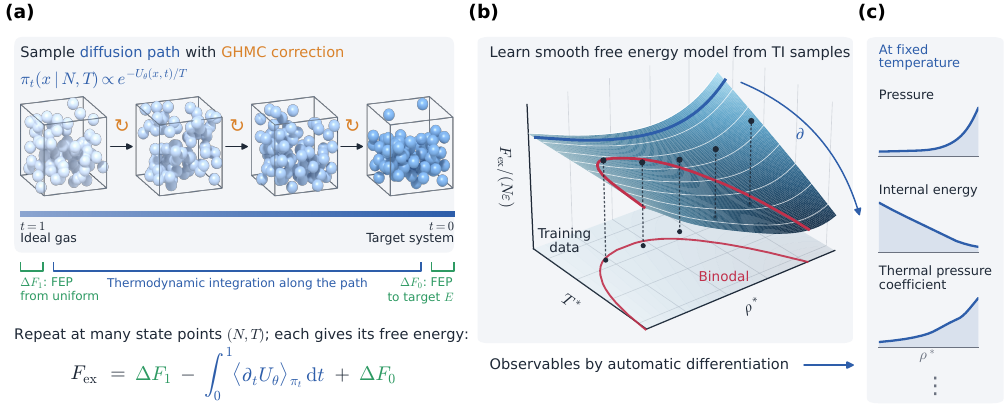}
  \caption{\label{fig:overview}
  Overview of the method.
  (a)~An energy-based diffusion model, trained on samples at a few state points of one temperature, defines a path from the ideal gas to the target system at any state point. The path is sampled with generalized Hamiltonian Monte Carlo (GHMC) corrector steps and the free energy follows from thermodynamic integration along the path and free-energy perturbation (FEP) corrections at both ends.
  (b)~Smooth free-energy surface fitted to these estimates, with the training state points of the diffusion model (black) and the binodal from its convex hull (red).
  (c)~Observables along the blue isotherm by automatic differentiation.}
\end{figure*}

%% =====================================================================================================================
\section{Introduction}

The free energy of a system determines its equilibrium thermodynamics: equilibrium observables and phase diagrams follow from its derivatives and its convex hull. Computing it by simulation, however, is costly. Standard routes, such as thermodynamic integration (TI),\cite{kirkwood1935statistical,frenkel2002understanding} free-energy perturbation and its bidirectional variants,\cite{zwanzig1954high,bennett1976efficient,shirts2008statistically} the Gibbs ensemble\cite{panagiotopoulos1987direct} or grand canonical histogram reweighting with finite-size scaling,\cite{ferrenberg1988new,wilding1995critical} work state point by state point. Mapping a phase diagram therefore requires many independent simulations, and for mixtures, where composition adds further dimensions to the state space, the number of required calculations grows quickly.

Equations of state interpolate between a limited set of simulations, so that not every state point has to be simulated. For simple fluids, accurate empirical forms exist\cite{johnson1993lennard,kolafa1994lennard} as well as perturbation theories.\cite{barker1967perturbation,weeks1971role} For mixtures, one usually falls back on mixing rules such as the van der Waals one-fluid approximation. For symmetric Lennard-Jones mixtures, it significantly overestimates the line of liquid--liquid critical points unless the binary interaction parameter is adjusted empirically to simulation data.\cite{antolovic2023phase} More recently, neural-network equations of state have been fitted as thermodynamically consistent models of the Helmholtz free energy to molecular-dynamics data.\cite{chaparro2023development} Such data, however, provide derivatives of the free energy, such as pressure, internal energy and heat capacities, rather than the free energy itself. Neural density functionals\cite{sammuller2024neural,robitschko2025learning} learn the excess free-energy functional of inhomogeneous fluids through its functional derivative from grand canonical simulations in external potentials, and give bulk and interfacial properties alike.

Generative models offer another route to free energies. Boltzmann generators\cite{noe2019boltzmann} and related flow-based methods\cite{wirnsberger2020targeted} provide the likelihood of their samples and hence free-energy estimates by reweighting to the target distribution. The efficiency of this reweighting depends on the overlap between model and target, which becomes increasingly demanding as the number of particles grows,\cite{chatterjee2018sample} since their relative entropy is typically extensive. For crystalline solids, whose configurations stay close to a lattice, flows yield accurate free energies for several hundred particles.\cite{wirnsberger2020targeted,wirnsberger2022normalizing} Liquids, whose configurations are not tied to a reference structure, are more demanding: absolute free energies of the liquid have been described as out of reach for purely flow-based methods,\cite{schebek2024efficient} and flows for liquids have so far been demonstrated for small systems or in combination with conventional simulations at reference states.\cite{coretti2025learning,klein2023equivariant}

In these approaches, the free energy of the model follows from its tractable likelihood, which restricts the model to invertible maps, and the remaining difference to the target is corrected by reweighting. Path-based estimators instead obtain free-energy differences by integrating or accumulating work along a sequence of intermediate distributions, as in neural thermodynamic integration,\cite{mate2024neural,mate2025solvation} escorted free-energy simulations\cite{vaikuntanathan2011escorted} or FEAT-type estimators.\cite{du2026feat}

Closest to our work, Schebek \emph{et al.}\cite{schebek2024efficient} mapped the solid--liquid coexistence line of the Lennard-Jones system with normalizing flows conditioned on temperature and pressure and trained on samples at a single reference state per phase, with free-energy differences from reweighting and the absolute free energies of the reference states from conventional methods. Conditional Boltzmann generators also reproduce signatures of the liquid--gas critical point of the Lennard-Jones fluid, limited mainly by the small accessible system size.\cite{de2026sampling} Diffusion models have been used to transfer across temperature as well: thermodynamic maps\cite{herron2024inferring} learn the temperature dependence with a score-based model trained at a few temperatures, e.g., on both sides of a phase transition, and generate configurations at intermediate temperatures without correcting the generated samples.

In this work, we use a diffusion model\cite{sohl2015deep,ho2020denoising,song2020score,salimans2021should} as a path for thermodynamic integration. Building on neural thermodynamic integration,\cite{mate2024neural} an energy-based diffusion model defines, for every state point, a path of distributions from the ideal gas to the target system. Unlike neural TI, we do not require the model to interpolate exactly between the ideal gas and the physical system.
Instead, free-energy perturbation connects the ends of the path to the ideal gas and the target. Since the free energy does not depend on the path, the estimate is asymptotically unbiased for any model.

As in flow-based reweighting, the correction at the target end requires overlap between model and target. But rather than a tractable likelihood, the path provides the free energy of the model by integration, so the model can be unconstrained.
All that TI requires are equilibrium samples at every intermediate time, which we generate with Metropolis-adjusted Markov chain Monte Carlo (MCMC) correctors. And since the correctors sample each distribution of the path directly, the path does not need to be the reverse of a diffusion process, which allows us to apply a model trained at a single temperature also at other temperatures. In our tests, the free energies remain accurate far from the training temperature.

With a single model trained at one temperature, we compute absolute free energies across densities, temperatures and compositions.
From these free energies we fit a smooth, symmetry-respecting free-energy surface, which gives access to all thermodynamic observables by automatic differentiation, including second derivatives such as the thermal pressure coefficient, and to phase diagrams via its convex hull, including three-phase coexistence in binary mixtures. We validate the approach for the Lennard-Jones fluid against exact thermodynamic integration in the same box and against the bulk equation of state.\cite{johnson1993lennard} For a symmetric binary Lennard-Jones mixture with weakened unlike attraction, the training temperature lies above the entire phase diagram, and the method still produces its critical end point, $\lambda$ line and three-phase coexistence, in agreement with grand canonical simulations\cite{wilding1997critical} and a neural density functional.\cite{robitschko2025learning}

%% =====================================================================================================================
\section{Theory and methods}
\label{sec:methods}

\subsection{Setting}
\label{sec:setting}
We consider a system of $N$ particles in a periodic box $\Omega = [0, L)^3$ of volume $V = L^3$. A configuration of the system is $x = (x_1, \dots, x_N) \in \Omega^N$, and the species of the particles are given by the labels $s = (s_1, \dots, s_N)$, with $N_a$ particles of species $a$. The particles interact through a potential energy $E(x; s)$ that we can evaluate and differentiate. The canonical ensemble predicts that the configurations are distributed according to
\begin{equation}
  p(x \mid T, s) = \frac{e^{-E(x;s)/T}}{Z}, \quad Z(T, s) = \int_{\Omega^N} e^{-E(x;s)/T}\, \dd x ,
  \label{eq:boltzmann}
\end{equation}
at a given temperature $T$, where we set $k_B = 1$ for simplicity. In general, the Helmholtz free energy for this system splits into an ideal-gas part, known analytically, and an excess part that contains all information about the interactions,
\begin{equation}
  \begin{gathered}
    F = F_\mathrm{id} + F_\mathrm{ex}, \qquad F_\mathrm{ex} = -T \ln \frac{Z}{V^N}, \\
    F_\mathrm{id} = -T \ln \prod_a \frac{V^{N_a}}{N_a!\, \Lambda_a^{3 N_a}},
  \end{gathered}
  \label{eq:fex}
\end{equation}
with the thermal wavelengths $\Lambda_a = 2\pi\hbar / \sqrt{2\pi m_a T}$ of particles of mass $m_a$. $F_\mathrm{ex}$ depends on the thermodynamic state through the partial densities $\rho_a = N_a / V$ and the temperature. Once the free energy per volume $f(\rho_1, \dots, \rho_n, T) = F/V$ is known, all thermodynamic properties of the system follow from its derivatives, e.g., pressure, internal energy density, and thermal pressure coefficient are given by
\begin{align}
  P = \sum_a \rho_a \frac{\partial f}{\partial \rho_a} - f,\,\,
  \frac{U}{V} = f - T \frac{\partial f}{\partial T},\,\,
  \gamma_V = \frac{\partial P}{\partial T},
  \label{eq:observables}
\end{align}
and the phase behavior follows from its convexity (Sec.~\ref{sec:hull}).

In addition to having access to the energy function $E$, we assume that we have access to equilibrium samples at a few state points, all at the same temperature $T_0$, e.g., sampled by molecular dynamics or Monte Carlo methods. The goal is to obtain $F_\mathrm{ex}$ over a whole region of state space, i.e., over densities, compositions and temperatures. The proposed method consists of three steps, which are illustrated in Fig.~\ref{fig:overview} and described in the following sections.
\begin{enumerate}
  \item We train an energy-based diffusion model on the configurations (Sec.~\ref{sec:diffusion}). For every state point it defines a path of distributions from the uniform distribution (the ideal gas) to the learned approximation of Eq.~\eqref{eq:boltzmann}.
  \item At each state point we estimate $F_\mathrm{ex}$ by thermodynamic integration (TI) along this path and free-energy perturbation (FEP) at its two ends (Sec.~\ref{sec:ti}), with samples of the path generated by a predictor-corrector scheme with MCMC correctors (Sec.~\ref{sec:sampling}).
  \item From these free-energy estimates we train a smooth free-energy surface, and obtain thermodynamic observables by automatic differentiation and phase diagrams from its convex hull (Secs.~\ref{sec:surface} and \ref{sec:hull}).
\end{enumerate}

\subsection{Energy-based diffusion model}
\label{sec:diffusion}
We use a variance-exploding diffusion process\cite{song2020score,sohl2015deep,ho2020denoising} on a torus as our generative model. A configuration $x_0$ is noised periodically by adding Gaussian noise of increasing standard deviation $\sigma(t)$, where $t \in [0, 1]$ is a continuous time/interpolation parameter. The noised configuration is
\begin{equation}
  \begin{gathered}
    x_t = \left(x_0 + \sigma(t)\, z\right) \bmod L, \qquad z \sim \mathcal N(0, I), \\
    \sigma(t) = \sigma_\mathrm{min}^{1-t}\, \sigma_\mathrm{max}^{t}, \qquad t \in [0, 1].
  \end{gathered}
  \label{eq:forward}
\end{equation}
We choose $\sigma_\mathrm{min}$ much smaller than the typical interparticle distance and $\sigma_\mathrm{max}$ of the order of the box length, so that the wrapped Gaussian at $t = 1$ is very close to the uniform distribution on $\Omega^N$, which we can identify with the ideal gas.

\paragraph*{Energy parameterization.}
We choose to not learn the score $\nabla_x\log \pi_t$ directly, but to parameterize the score as the gradient of a scalar energy function $U_\theta(x, t; s)$ with learnable parameters $\theta$.\cite{salimans2021should,du2023reduce} We write
\begin{equation}
  U_\theta(x, t; s) = \frac{E_\theta(x, t; s)}{\sigma(t)}
  \label{eq:energy_param}
\end{equation}
with an equivariant message passing neural network $E_\theta$ on a distance-based graph (details in Appendix~\ref{app:arch}). The factor $1/\sigma(t)$ keeps the network output of order one at all noise levels and facilitates training. Together with a temperature $T$, the energy defines for every state point $(N, s, T)$ a path of distributions $\{\pi_t\}_{t\in[0,1]}$
\begin{equation}
  \pi_t(x \mid T, s) = \frac{e^{-U_\theta(x,t;s)/T}}{Z_t}, \quad Z_t = \int_{\Omega^N} e^{-U_\theta(x,t;s)/T}\, \dd x,
  \label{eq:path}
\end{equation}
with score $\nabla_x \ln \pi_t = -\nabla_x U_\theta / T$. The model is trained by denoising score matching\cite{vincent2011connection,hyvarinen2005estimation} on the configurations at $T_0$,
\begin{equation}
  \mathcal L(\theta) = \mathbb E_{t \sim \mathcal U(0,1)}\, \mathbb E_{x_0, s}\, \mathbb E_{z}
  \left\| \frac{\sigma(t)}{T_0} \nabla_x U_\theta(x_t, t; s) - z \right\|^2 ,
  \label{eq:dsm}
\end{equation}
to mimic the noised data distribution at each time $t$, with $x_t$ and $z$ as in Eq.~\eqref{eq:forward}. In the limit of perfect training, $\pi_t(\cdot \mid T_0, s)$ is the noised data distribution at every $t$, which we can use as the path for calculating the free energy through TI. In particular, for $\sigma_\mathrm{min} \to 0$, the sampled distribution converges to the target distribution and the energy functions agree up to an $x$-independent offset, i.e., $U_\theta(\cdot, 0; s) = E + c(0; N, s)$.

\paragraph*{Implicit conditioning.}
In practice, we want to use the generative model as a conditional model, i.e., to sample at any temperature, density and composition. Density and composition require no explicit conditioning. The number of particles $N$ and their species labels are fixed by the noise configuration from which sampling starts, and they enter the network as the nodes of the graph and their labels. Because the network is a graph neural network, it accepts any number of nodes, and since the volume is fixed, $N$ and the species labels determine density and composition. Temperature, in contrast, is not an input of the network at all: it enters only through the Boltzmann factor in Eq.~\eqref{eq:path}, because $E$ does not explicitly depend on it. If $U_\theta(\cdot, 0; s) = E + c(0; N, s)$, then $\pi_0(\cdot \mid T)$ is the correct Boltzmann distribution at \emph{every} temperature, even though the model was trained at $T_0$ only. At intermediate times, however, $\pi_t(\cdot \mid T) \propto \pi_t(\cdot \mid T_0)^{T_0/T}$ is a tempered version of the noised data distribution, not the noised distribution of the system at temperature $T$. The reverse diffusion with the tempered score is therefore not consistent with the path, and sampling from $\pi_t$ has to be enforced explicitly by MCMC (Sec.~\ref{sec:sampling}).

\paragraph*{Gauge fixing.}
Denoising score matching constrains only $\nabla_x U_\theta$. Any $x$-independent offset $U_\theta \to U_\theta + c(t; N, s)$ leaves all distributions $\pi_t$ unchanged and is not determined by training. It does, however, shift the TI integrand $\langle \partial_t U_\theta \rangle_t$ by $\partial_t c$. The total free energy~\eqref{eq:ti} is invariant: the integral term changes by $c(0) - c(1)$, and the two endpoint terms change by $c(1) - c(0)$. In practice, though, the offset chosen by the network can vary by orders of magnitude more than $F_\mathrm{ex}$ itself over $t \in [0,1]$, and then numerical errors become significant and can accumulate. We therefore decided to fix the gauge after training the generative model. With the network frozen, a small MLP $g_\phi(t, N, s)$ is fitted to the mean energy per particle on noised training configurations, with the offset parameterized like the energy, Eq.~\eqref{eq:energy_param}, as $g_\phi/\sigma(t)$,
\begin{equation}
  % previous: \frac{U_\theta(x_t, t; s)}{N} - g_\phi(t, N, s)
  \phi^\ast = \arg\min_\phi\; \mathbb E_{t, x_0, z} \left[ \frac{U_\theta(x_t, t; s)}{N} - \frac{g_\phi(t, N, s)}{\sigma(t)} \right]^2 ,
  \label{eq:gauge}
\end{equation}
and $U_\theta - N g_\phi/\sigma(t)$ is used in all subsequent calculations as a replacement for $U_\theta$. The gauge function depends on the state labels but not on $x$, so forces, samples and the exact free energy are unchanged. Only the integrand becomes smaller, see Fig.~\ref{fig:gauge}.

\subsection{Thermodynamic integration along the diffusion path}
\label{sec:ti}

For a given state point $(N, s, T)$, the model defines a path of distributions $\pi_t(x) = e^{-U_\theta(x, t; s)/T}/Z_t$ with $Z_t = \int_{\Omega^N} e^{-U_\theta(x,t;s)/T}\,\dd x$ (Eq.~\eqref{eq:path}), which starts close to the uniform distribution at $t = 1$ and ends close to the target at $t = 0$. Inserting $Z_1$ and $Z_0$ into the definition of the excess free energy, Eq.~\eqref{eq:fex}, splits it into three parts,
\begin{equation}
  F_\mathrm{ex} = -T\ln\frac{Z}{V^N}
  = \underbrace{-T\ln\frac{Z_1}{V^N}}_{\Delta F_1}
  \;\underbrace{-\,T\ln\frac{Z_0}{Z_1}}_{F_0 - F_1}
  \;\underbrace{-\,T\ln\frac{Z}{Z_0}}_{\Delta F_0} ,
  \label{eq:split}
\end{equation}
from the ideal gas to the start of the path, along the path, and from its end to the target. The middle term follows by thermodynamic integration (TI)\cite{kirkwood1935statistical}: with $F_t = -T\ln Z_t$, differentiation under the integral gives $\dd F_t/\dd t = \langle \partial_t U_\theta(x, t; s) \rangle_{\pi_t}$, and hence
\begin{equation}
  F_\mathrm{ex} = \Delta F_1 \;-\; \int_0^1 \left\langle \partial_t U_\theta \right\rangle_{\pi_t} \dd t \;+\; \Delta F_0 .
  \label{eq:ti}
\end{equation}
The two endpoint terms are ratios of partition functions, which we evaluate as exponential averages by free-energy perturbation (FEP)\cite{zwanzig1954high}: $Z_1/V^N$ is the average of $e^{-U_\theta(x,1)/T}$ over uniformly distributed configurations, and $Z/Z_0$ the average of $e^{-[E - U_\theta(x,0)]/T}$ over $\pi_0$,
\begin{align}
  \Delta F_1 &= -T \ln \left\langle e^{-U_\theta(x, 1; s)/T} \right\rangle_{x \sim \mathcal U(\Omega^N)}, \label{eq:fep1}\\
  \Delta F_0 &= -T \ln \left\langle e^{-[E(x;s) - U_\theta(x, 0; s)]/T} \right\rangle_{x \sim \pi_0}. \label{eq:fep0}
\end{align}
Equation~\eqref{eq:ti} holds for \emph{any} $U_\theta$. The model defines the path, and the quality of training affects the efficiency, through the equilibration along the path and the overlap in $\Delta F_0$. The estimate of $\Delta F_1$ has small variance, since $\pi_1$ is almost uniform. $\Delta F_0$ measures the remaining mismatch between the model at $t = 0$ and the target. It is a one-sided exponential average, and it is in principle always needed for the diffusion model, since a perfectly trained model still has some finite noise $\sigma_\mathrm{min}$.

\paragraph*{Why not BAR or MBAR?}
Bidirectional estimators such as the Bennett acceptance ratio (BAR)\cite{bennett1976efficient} or MBAR\cite{shirts2008statistically} have lower variance than one-sided FEP, but they require equilibrium samples from both ends, i.e., from the Boltzmann distribution~\eqref{eq:boltzmann} at every state point. Producing those would require a full simulation at every state point, whereas our method needs samples of the target system only for training, at a few state points. Equations~\eqref{eq:fep1} and \eqref{eq:fep0} use only uniform configurations and samples generated along the model path.

\subsubsection{Sampling along the path}
\label{sec:sampling}

The integrand of Eq.~\eqref{eq:ti} has to be averaged over samples of $\pi_t$ at every grid point. We use a predictor-corrector scheme (Algorithm~\ref{alg:sampling}). $B$ independent trajectories start from uniform configurations at $t = 1$. Each step from $t$ to $t' = t - \Delta t$, with $\Delta t = 1/K$, consists of an Euler--Maruyama predictor step of the reverse SDE with the score at temperature $T$, $\xi \sim \mathcal N(0, I)$, and the diffusion coefficient $g(t) = \sqrt{\dd\sigma^2/\dd t}$,
\begin{equation}
  x \leftarrow \left[ x - g(t)^2 \frac{\nabla_x U_\theta(x, t; s)}{T}\, \Delta t + g(t) \sqrt{\Delta t}\; \xi \right]
  \bmod L,
  \label{eq:predictor}
\end{equation}
followed by $M$ steps of generalized Hamiltonian Monte Carlo (GHMC)\cite{duane1987hybrid, horowitz1991generalized,neal2011mcmc} that target $\pi_{t'}$. Each GHMC step partially refreshes auxiliary momenta $v$ (unit masses, $v \sim \mathcal N(0, T\,\mathbb{I})$), makes one leapfrog step with step size $h$, and accepts or rejects the result with a Metropolis test on $H(x, v) = U_\theta(x, t') + \tfrac12 |v|^2$. On rejection the momenta are reversed. Refreshing preserves the momentum distribution and leapfrog followed by momentum reversal is a volume-preserving involution, also on the torus.\cite{horowitz1991generalized,neal2011mcmc} For a given $h$, every corrector step therefore leaves $\pi_{t'}$ exactly invariant, for any $U_\theta$. The momenta are carried along the whole trajectory, so particles move ballistically rather than diffusively over successive corrector steps. The step size is adapted per trajectory toward a target acceptance rate $a^\ast$, which affects only the speed of equilibration, not the sampled distribution, by a stochastic-approximation update of $\ln h$ with constant gain.\cite{andrieu2008tutorial} Strictly, this adaptation breaks exact invariance, since $h$ depends on past acceptances. Guarantees for adaptive MCMC require the adaptation to vanish. Here, however, the target $\pi_t$ changes at every step anyway, and the remaining error is a finite equilibration lag, which we quantify directly by convergence tests against reference free energies (Sec.~\ref{sec:res_estimator}). Per trajectory, one sampling run costs $K(1 + M)$ evaluations of $U_\theta$ and its gradients. $\partial_t U_\theta$ is obtained from the same backward pass. An overview of the sampling procedure is given in Algorithm~\ref{alg:sampling}.  

The correctors are needed for two reasons. First, the learned score is only approximate, so the predictor alone lags behind the path defined by the learned energy. Second, for $T \ne T_0$ or for state points outside the training set, the tempered reverse SDE does not transport $\pi_1(\cdot \mid T, s)$ into $\pi_t(\cdot \mid T, s)$ even for a perfectly trained model (Sec.~\ref{sec:diffusion}). A Metropolis-adjusted corrector targets $\pi_t$ directly, so imperfect training and temperature transfer show up only as a finite equilibration lag, which can be reduced systematically by increasing $M$, and which can be checked by convergence tests. An alternative would be to correct the predictor by importance weights accumulated along the path, as in annealed importance sampling,\cite{neal2001annealed} sequential Monte Carlo\cite{del2006sequential} or Feynman--Kac-type correctors.\cite{skreta2025feynman} The number of samples such weights require grows exponentially with the relative entropy, which typically grows with system size.\cite{chatterjee2018sample} In our method with MCMC correctors, reweighting enters only through the free-energy perturbation at the two ends of the path.

\subsection{From state points to a free-energy surface}
\label{sec:surface}

\paragraph*{Dataset.}
We choose a region $\mathcal R$ of state space in which we need the free energy, and draw state points $y_i = (\rho_{1,i}, \dots, \rho_{n,i}, T_i)$ uniformly in it. In a fixed box the densities take only the discrete values $N_a/V$. For every state point, one sampling run with $B$ trajectories (Algorithm~\ref{alg:sampling}) gives an estimate $F_{\mathrm{ex},i}$.
The runs at different state points are independent and use the same trained model, so the dataset can be extended at any time in parallel, at the cost of one sampling run per new state point.

\paragraph*{Model.}
We represent the free energy per volume as the analytic ideal-gas part plus a neural network,
\begin{equation}
  \begin{aligned}
    f_\theta(\rho, T) &= \sum_a \rho_a T \left[ \ln(\rho_a \Lambda_a^3) - 1 \right]
      + \frac{\bar\varphi_\theta(\rho, T) - \bar\varphi_\theta(0, T)}{V}, \\
    \bar\varphi_\theta(\rho, T) &= \frac{1}{|G|} \sum_{P \in G} \varphi_\theta(P\rho, T),
  \end{aligned}
  \label{eq:fmodel}
\end{equation}
where $\varphi_\theta$ is an MLP with smooth (GELU) activations, and $G$ is the group of species permutations under which $E$ is invariant ($G$ is trivial for a mixture without such symmetry). Subtracting the value at $\rho = 0$ makes the excess part vanish in the ideal-gas limit,\cite{chaparro2023development} and the average over $G$ makes $f_\theta$ exactly symmetric. Being smooth, $f_\theta$ can be differentiated to any order, and Eq.~\eqref{eq:observables} gives all observables by automatic differentiation.

\begin{algorithm}[t]
\caption{Predictor-corrector sampling with thermodynamic integration at one state point $(N, s, T)$. All operations act on $B$ trajectories in parallel; $H(x, v) = U_\theta(x, t) + \tfrac12 |v|^2$; $\alpha$: momentum persistence, $\kappa$: adaptation gain of the step size $h$ (Table~\ref{tab:hyper}).}
\label{alg:sampling}
\begin{algorithmic}[1]
  \State $x \sim \mathcal U(\Omega^N)$, $v \sim \mathcal N(0, T\,\mathbb{I})$, $t \gets 1$  % previous: v \sim \mathcal N(0, T I)
  \For{$k = K, \dots, 1$}
    \State $I_k \gets \langle \partial_t U_\theta(x, t) \rangle_B$ \Comment{TI integrand}
    \State predictor step~\eqref{eq:predictor}; $\;t \gets t - \Delta t$
    \For{$m = 1, \dots, M$} \Comment{GHMC on $\pi_t$}
      \State $v \gets \alpha v + \sqrt{(1-\alpha^2)\,T}\, \xi$
      \State $v' \gets v - \frac h2 \nabla_x U_\theta(x, t)$
      \State $x' \gets (x + h v') \bmod L$
      \State $v' \gets v' - \frac h2 \nabla_x U_\theta(x', t)$
      \If{$u < e^{-[H(x', v') - H(x, v)]/T}$, $u \sim \mathcal U(0,1)$}
        \State $(x, v) \gets (x', v')$, $\;a \gets 1$
      \Else
        \State $v \gets -v$, $\;a \gets 0$
      \EndIf
      \State $\ln h \gets \ln h + \frac\kappa2 (a - a^\ast)$
    \EndFor
  \EndFor
  \State $I_0 \gets \langle \partial_t U_\theta(x, 0) \rangle_B$
  \State $F_\mathrm{ex} \gets \Delta F_1 - \mathrm{Simpson}(I_0, \dots, I_K) + \Delta F_0$
\end{algorithmic}
\end{algorithm}

\paragraph*{Robust loss.}
The TI estimates are noisy: the endpoint perturbation $\Delta F_0$ is a one-sided exponential average, whose error is skewed and heavy-tailed at state points where the overlap between model and target is poor. A few data points can therefore deviate by many times the typical statistical error. In a least-squares fit, the pull of a data point grows linearly with its residual, so that such outliers distort the surface locally, and the distortion is amplified in the derivatives that enter Eq.~\eqref{eq:observables}. We therefore fit the excess part $f_{\mathrm{ex},\theta}$ of Eq.~\eqref{eq:fmodel} to the data $F_{\mathrm{ex},i}/V$ at the state points $y_i$ with the Huber loss,\cite{Huber1964}
\begin{equation}
  \begin{gathered}
    \mathcal L_\mathrm{H} = \frac{1}{n} \sum_{i=1}^{n} \ell_\delta\!\left( f_{\mathrm{ex},\theta}(y_i) - \frac{F_{\mathrm{ex},i}}{V} \right), \\
    \ell_\delta(r) =
    \begin{cases}
      \tfrac12 r^2, & |r| \le \delta, \\
      \delta \left( |r| - \tfrac12 \delta \right), & |r| > \delta,
    \end{cases}
  \end{gathered}
  \label{eq:huber}
\end{equation}
which is quadratic in the residual up to a threshold $\delta$ and linear beyond it. We choose $\delta$ of the same order as, but larger than, the typical statistical error of the data. Ordinary points are then fitted in the least-squares regime, while the pull of outliers is bounded by $\delta$.

\paragraph*{Smoothness penalty.}
The fit constrains $f$ only at the data points, while the observables Eq.~\eqref{eq:observables} are its first and second derivatives. Between the data points, these derivatives are therefore set by the inductive bias of the model family alone. We make this bias explicit by penalizing the third derivatives of the excess part along each input, which suppresses oscillations without biasing the second derivatives themselves,
\begin{equation}
  \mathcal L = \mathcal L_\mathrm{H} + w \sum_{d} \left\langle \left( \frac{\Delta_{d}^{3} f_{\mathrm{ex},\theta}(y)}{h_d^{3}} \right)^2 \right\rangle_{y \in \mathcal C},
  \label{eq:smooth}
\end{equation}
where, with $e_d$ the unit vector along input $d$ (a density or the temperature) and step $h_d$,
\begin{equation}
  \begin{aligned}
    \Delta_d^3 f(y) = {}& -f(y - h_d e_d) + 3 f(y) \\
    & - 3 f(y + h_d e_d) + f(y + 2 h_d e_d)
  \end{aligned}
  \label{eq:fd3}
\end{equation}
approximates $h_d^3\, \partial^3 f/\partial y_d^3$. The step $h_d$ is a small fraction (2\%) of the range of input $d$. The collocation points $\mathcal C$ are redrawn in every epoch as random convex combinations of pairs of training inputs, so they fill the sampled region even if it is not rectangular. The penalty vanishes for quadratic functions, so it does not bias $f$ or its first and second derivatives at leading order. Penalties on first or second differences would bias the observables directly. The weight $w$ is chosen small enough that the validation loss does not deteriorate.

\paragraph*{Ensembles and uncertainties.}
We train an ensemble of five models\cite{lakshminarayanan2017simple} from different random initializations and use the ensemble mean as the prediction.
All members are trained on the same data, so their spread reflects the variability of the fit where the data constrain it only weakly. It does not include the statistical uncertainty of the data, which would require refitting to resampled data. Systematic errors are assessed separately by comparison with reference calculations (Sec.~\ref{sec:reference}).

\subsection{Phase equilibria from the convex hull}
\label{sec:hull}

At fixed $T$, a system with overall densities $\rho^0 = (\rho_1, \dots, \rho_n)$ can lower its free energy by splitting into coexisting phases whenever a combination of points of $f$ lies below $f(\rho^0)$. The equilibrium free energy density is therefore the lower convex hull of $f$. Points where the hull touches $f$ are stable homogeneous phases, and a face of the hull that touches $f$ in $m$ points describes the coexistence of $m$ phases, whose fractions follow from the barycentric coordinates of $\rho^0$. Since the face is a common tangent plane, all coexisting phases have equal chemical potentials and pressures, and for $n$ species at most $n + 1$ phases coexist at fixed $T$. We apply this construction to the free energy of the finite box, i.e., we describe coexistence of macroscopic phases whose free energy density is that of the box, without interfacial contributions.

For one component, the hull reduces to the common-tangent construction on $f(\rho)$. It gives the binodal, which ends at the critical point where the coexisting densities merge. The spinodal, the limit of local stability, follows separately from the curvature, $\partial^2 f/\partial\rho^2 = 0$.

For a mixture whose energy is symmetric under exchange of two species, the construction simplifies at the symmetric composition $x = N_1/N = 1/2$: by symmetry, all phases that coexist with a state at $x = 1/2$ have equal chemical potentials of the two species. Coexistence in the total density then follows from $f_\mathrm{min}(\rho) = \min_x f(\rho, x)$, the Legendre transform at vanishing exchange chemical potential, by a one-dimensional common-tangent construction. It gives the gas, mixed-liquid and demixed-liquid branches, and a critical end point where the liquid coexisting with the gas changes from mixed to demixed. Continuous demixing occurs on the $\lambda$ line, $\partial^2 f/\partial x^2 = 0$ at $x = 1/2$ and fixed $\rho$, which is stable only outside the liquid--gas coexistence region.

Numerically, we compute the lower hull of $f(\rho_1, \rho_2)$ on a grid in total density and composition with Qhull\cite{barber1996quickhull} (via SciPy\cite{2020SciPy-NMeth}). One-dimensional constructions, for the one-component fluid and for the symmetric mixture at $x = 1/2$, we refine by solving the common-tangent conditions, equal chemical potential and pressure, with Newton's method.

\subsection{Reference calculations}
\label{sec:reference}

To separate errors of the method from finite-size effects, we compare with reference calculations for the same box and the same truncated potential. Reference free energies are obtained by conventional TI in HOOMD-blue\cite{anderson2020hoomd} along a soft-core path from the ideal gas to the target potential. Equilibration at every point of the path uses Metropolis-adjusted molecular dynamics with the exact truncated pair energy. Reference observables ($P$, $U$, $\gamma_V$) come from molecular dynamics in the same box. Literature results for the bulk systems are introduced together with the systems in Sec.~\ref{sec:results}. For more details see Appendix~\ref{app:hoomd}.

%% =====================================================================================================================
\section{Results}
\label{sec:results}
We apply the method to two systems in the same periodic cubic box of side length $L = 6\sigma$: the one-component Lennard-Jones (LJ) fluid and a symmetric binary LJ mixture. In both, the pair potential $u_{ab}(r) = 4\varepsilon_{ab}[(\sigma/r)^{12} - (\sigma/r)^{6}]$ is truncated, but not shifted, at a cutoff $r_c$, and all particles have the same diameter $\sigma$ and mass. We use reduced units, $T^* = k_BT/\varepsilon$ and $\rho^* = \rho\sigma^3$, with $\varepsilon$ the well depth between like particles. All free energies, binodals and critical points refer to this finite box, i.e., to the same box as the training data. We compare them first with reference calculations in the same box (Sec.~\ref{sec:reference}), which isolates the error of the method, and then with bulk results from the literature, which adds the finite-size effects of the box.

For each system, the diffusion model is trained on equilibrium configurations at a single temperature, $T^*=1.25$. Particle numbers are chosen as five values in the range $N = 40$--$200$, and for the mixture also four compositions $x = N_1/N$ in the range $0.2$--$0.8$, for a total of five state points in the one-component case and 20 state points in the mixture case. The free-energy datasets consist of state points drawn uniformly in the region of interest, each evaluated with one batch of 64 trajectories of $K = 50$ diffusion steps with $M = 40$ corrector steps each (Sec.~\ref{sec:sampling}). 

\subsection{Accuracy of the free-energy estimator}
\label{sec:res_estimator}

We first test our free-energy estimator (Sec.~\ref{sec:ti}) on its own, without fitting a free-energy surface. As reference we use exact free energies in the same box from conventional thermodynamic integration (Appendix~\ref{app:hoomd}) for the LJ fluid ($r_c = 3\sigma$) at nine state points, $N = 120$, $180$ and $200$ ($\rho^* = 0.56$, $0.83$ and $0.93$) at $T^* = 1.0$, $1.25$ and $1.5$. For each state point we run four independent batches of 64 trajectories and compare time grids $K \times M$ at a fixed cost of about 2000 network evaluations per trajectory, with and without the gauge.

\begin{figure}[t]
\includegraphics[width=8.5cm]{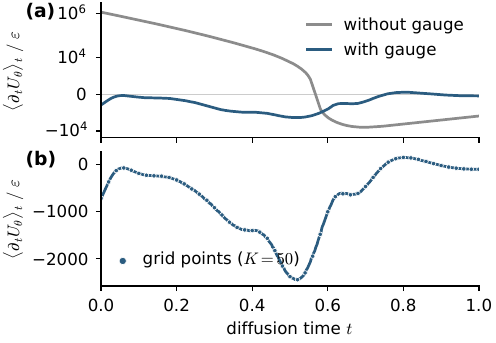}
\caption{\label{fig:gauge} TI integrand $\langle\partial_t U_\theta\rangle_t$ of the one-component model at $N=180$, $T^*=1.25$, with and without the fitted gauge. (a) Without the gauge the integrand grows to about $10^6\varepsilon$ toward $t\to0$, and $F_\mathrm{ex}$ results from its cancellation against the endpoint terms. (b) With the gauge it is smooth and of moderate size. The dots mark the $K=50$ diffusion steps used in production.}
\end{figure}

The gauge, Eq.~\eqref{eq:gauge}, leaves the samples unchanged but changes the size of the integrand (Fig.~\ref{fig:gauge}). Without it, $\langle\partial_t U_\theta\rangle_t$ grows to $\sim 10^6\varepsilon$ toward $t\to0$, and the free energy results from the difference of an integral and an endpoint term that are each several hundred times larger than $F_\mathrm{ex}$. Small numerical errors, from the single-precision time grid and the quadrature, are amplified accordingly, and removing the gauge increases the error on all grids (Table~\ref{tab:gauge}). With the gauge, the integrand is smooth and several hundred times smaller, so that the 50 points of a uniform grid resolve it (Fig.~\ref{fig:gauge}b). At nearly the same number of network evaluations, the coarse grid with many corrector steps is therefore considerably more accurate than the fine grid with few: three corrector steps leave an equilibration lag (Sec.~\ref{sec:sampling}) that biases $F_\mathrm{ex}$ upwards. Conversely, the number of diffusion steps can be reduced at the same cost only as long as the integrand is resolved. With the gauge, $20 \times 99$ remains accurate at lower densities but starts to degrade at the highest density, where the integrand varies most. Without the gauge, the error on this grid grows to $20$--$30\varepsilon$ (Table~\ref{tab:gauge}). With the production setting, $50 \times 40$ with the gauge, the excess free energy of the box thus deviates from the exact value by about $0.01\varepsilon$ per particle, and the mean deviation is small compared with the scatter (Table~\ref{tab:gauge}).

\begin{table}[t]
\caption{\label{tab:gauge} Effect of gauge fixing: error of $F_\mathrm{ex}$ (per box, in units of $\varepsilon$) against exact thermodynamic integration in the same box: mean, root-mean-square and maximum over nine state points of the LJ fluid, for $K \times M$ diffusion $\times$ corrector steps. All grids need about the same number of network evaluations per trajectory, $K(M+1) \approx 2000$.}
\begin{tabular}{lcccc}
 steps & gauge & mean & RMS & max \\ \hline
 $500 \times 3$ & yes / no & $+2.34$ / $+7.82$ & $4.11$ / $9.03$ & $8.63$ / $15.61$ \\
 $50 \times 40$ & yes / no & $\mathbf{+0.32}$ / $+0.90$ & $\mathbf{1.67}$ / $1.75$ & $\mathbf{2.78}$ / $3.75$ \\
 $20 \times 99$ & yes / no & $-1.19$ / $-22.16$ & $3.14$ / $23.18$ & $6.55$ / $29.27$ \\
\end{tabular}

\end{table}

\subsection{Lennard-Jones fluid}
\label{sec:res_lj}

\begin{figure}[t]
  \centering
  \includegraphics[width=8.5cm]{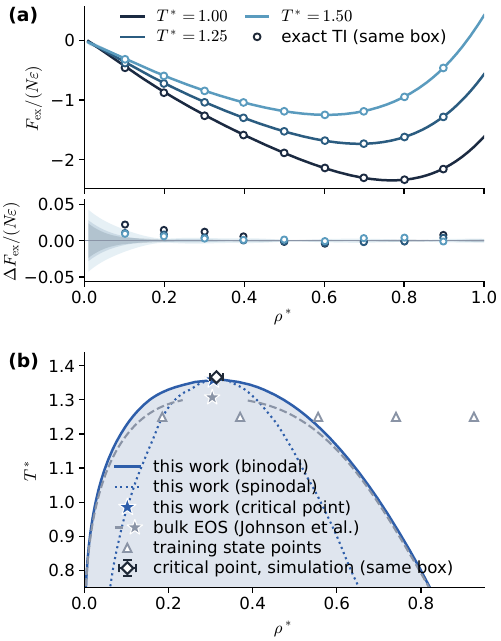}
  \caption{\label{fig:lj_phase}
  LJ fluid in the finite box. (a)~Excess free energy per particle of the learned model (lines) and exact thermodynamic integration in the same box (circles) at nine densities and three temperatures. $T^* = 1.25$ is the temperature of the training data. Lower panel: deviation, shaded bands: $\pm 1$ standard deviation over the five ensemble members, error bars: statistical error of the reference.
  (b)~Phase diagram from the convex hull of the learned free energy: binodal (solid), spinodal (dotted) and critical point (star), compared with the critical point of the same box from simulation (diamond) and the bulk equation of state (dashed line, gray star).\cite{johnson1993lennard} Triangles mark the state points of the training data of the diffusion model. The free energies at all other temperatures are obtained with the same model. The phase diagram includes the tail correction.}
\end{figure}

The dataset of the LJ fluid (cutoff radius $r_c = 3\sigma$) contains 4096 state points at $\rho^* \le 1.1$ and $0.625 \le T^* \le 1.5$. Figure~\ref{fig:lj_phase}(a) compares the excess free energy per particle of the fitted model with exact TI in the same box at nine densities $\rho^* = 0.1, \dots, 0.9$ and three temperatures. Over the whole density range the deviation stays within $1.6\varepsilon$ per box (RMS $0.5\varepsilon$), smaller than the scatter of the individual estimates in Sec.~\ref{sec:res_estimator}. Per particle this is below $0.008\varepsilon$ for $\rho^* \ge 0.4$. At the lowest densities the per-particle deviation is larger (up to $0.02\varepsilon$ at $\rho^* = 0.1$, $N = 22$), because a similar error per box is shared among few particles.

The phase diagram follows from the convex hull of the free energy (Sec.~\ref{sec:hull}). To compare with the bulk equation of state of the full potential,\cite{johnson1993lennard} we add the standard mean-field tail correction for $r > r_c$,\cite{allen2017computer} $f_\mathrm{tail} = \tfrac{8\pi}{3}\rho^2\varepsilon\sigma^3[\tfrac13(\sigma/r_c)^9 - (\sigma/r_c)^3]$, to the model and to the same-box reference alike (Fig.~\ref{fig:lj_phase}b). The model places the critical point of the box at $T_c^* = 1.358$ and $\rho_c^* = 0.307$. This agrees in temperature within $0.6\%$, and in density within the uncertainty, with the critical point of the same box from molecular dynamics, $T_c^* = 1.366(3)$ and $\rho_c^* = 0.314(15)$, determined as the highest temperature at which the pressure isotherms still have a region of negative slope (Appendix~\ref{app:hoomd}). The bulk equation of state gives $T_c^* = 1.313$ and $\rho_c^* = 0.310$. The difference of about $4.0\%$ in $T_c$ is therefore a finite-size effect of the $6\sigma$ box, which the model reproduces, and not an error of the method. A bulk critical point would require finite-size scaling over several box sizes, which is beyond the scope of this work.\cite{binder1981finite,wilding1995critical} Away from the critical point the binodals of the box and of the bulk equation of state approach each other.

\begin{figure}[t]
  \centering
  \includegraphics[width=8.5cm]{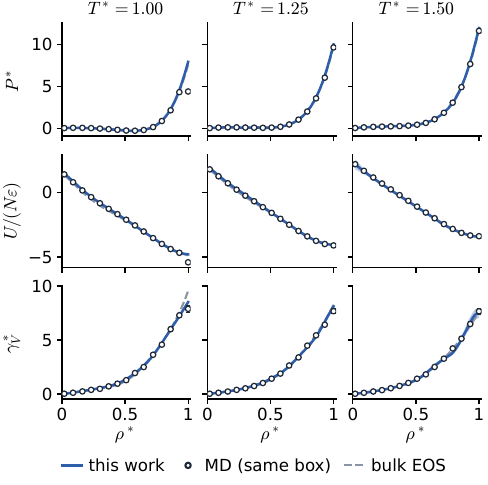}
  \caption{\label{fig:lj_observables}
  Pressure, internal energy and thermal pressure coefficient $\gamma_V = (\partial P/\partial T)_V$ of the LJ fluid along three isotherms, obtained by automatic differentiation of the learned free energy (lines), compared with molecular dynamics in the same box (circles) and the bulk equation of state (dashed). Shaded bands: $\pm 1$ standard deviation over the five ensemble members.}
\end{figure}

The observable equations of state follow by automatic differentiation of the same free-energy model, Eq.~\eqref{eq:observables}. Pressure, internal energy and the thermal pressure coefficient agree with molecular dynamics in the same box along all three isotherms (Fig.~\ref{fig:lj_observables}), including $\gamma_V$, which depends on the mixed derivative $\partial^2 f/\partial\rho\,\partial T$ and is not constrained directly by the data. The only deviations occur at $T^* = 1$ and $\rho^* \approx 1$, beyond the freezing density.

\begin{figure}[t]
  \includegraphics[width=8.5cm]{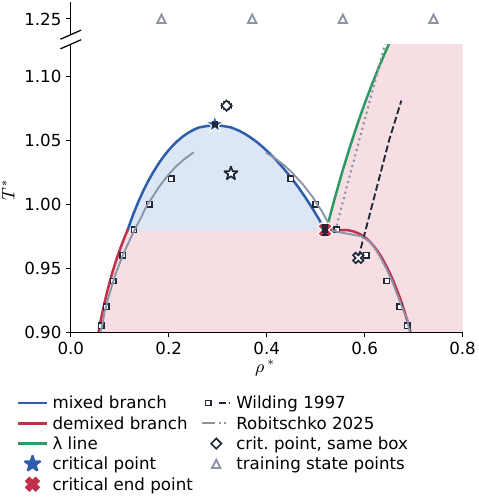}
  \caption{\label{fig:mix_phase}%
  Phase diagram of the symmetric binary mixture at equal composition:
  mixed branch (gas and mixed liquid) and demixed branch (gas and two demixed liquids),
  meeting at the critical end point, and $\lambda$ line of continuous demixing above it.
  Shading: coexistence of gas and mixed liquid (blue) and demixed states (red),
  including three-phase coexistence below the critical end point.
  Compared with grand canonical simulations\cite{wilding1997critical}
  (open symbols; coexistence densities: peak positions of the density distribution at a single box size, $L = 10\sigma$, without finite-size extrapolation),
  a neural density functional\cite{robitschko2025learning}
  and the critical point of the same box from simulation.
  Triangles above the axis break mark the training data of the diffusion model,
  at $T^* = 1.25$ and $x = 0.2$--$0.8$:
  the training temperature lies far above the liquid--gas critical point and the critical end point,
  and $x = 1/2$ is not among the training compositions.}
\end{figure}

\begin{figure*}[t]
  \includegraphics[width=17cm]{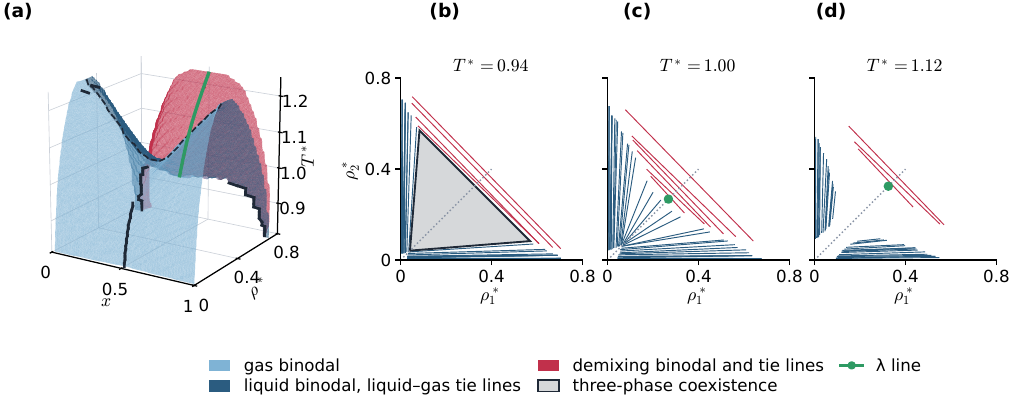}
  \caption{\label{fig:mix_3d}
  (a)~Phase diagram of the symmetric binary mixture in the space of total density, composition and temperature, from the lower convex hull of the learned free energy at each temperature: boundaries of the liquid--gas and demixing coexistence regions, critical lines (dashed), edges of the three-phase region (black) and $\lambda$ line (green).
  (b)--(d)~Isothermal sections in the plane of the partial densities, where tie lines are straight: below the critical end point with three-phase coexistence (b), between the critical end point and the liquid--gas critical point (c), and above the liquid--gas critical point at $x = 1/2$ (d).}
\end{figure*}

\subsection{Symmetric binary Lennard-Jones mixture}
\label{sec:res_mix}

The mixture has $\varepsilon_{11} = \varepsilon_{22} = \varepsilon$ and $\varepsilon_{12} = 0.7\varepsilon$, truncated at $r_c = 2.5\sigma$. This model was studied by grand canonical simulations with finite-size scaling\cite{wilding1997critical} and by a neural density functional.\cite{robitschko2025learning} For this ratio, the liquid--gas binodal is cut by a $\lambda$ line of continuous demixing at a critical end point (CEP), below which a gas coexists with two demixed liquids. The diffusion model is trained at $T^* = 1.25$ with compositions $x = 0.2$, $0.4$, $0.6$ and $0.8$ (mole fraction of species~1). This training temperature lies well above the critical end point and the liquid--gas critical point of the box (Table~\ref{tab:points}), and $x = 1/2$ is not among the training compositions. For the free-energy dataset, we compute free energies at $12\,288$ state points with $\rho^* \le 0.8$, $0.875 \le T^* \le 1.2$ and all compositions $0 \le x \le 1$, all below the training temperature. The free-energy model is symmetric under exchange of the two species (Sec.~\ref{sec:surface}).

\begin{table}
\caption{\label{tab:points}Characteristic points of the mixture at $x = 1/2$ ($r_c = 2.5\sigma$): liquid--gas critical point, critical end point (CEP) and temperature $T_\lambda^*$ of the $\lambda$ line at $\rho^* = 0.663$ (Sec.~\ref{sec:hull}). This work: finite box ($L = 6\sigma$); uncertainties are the standard deviation over the five ensemble members. Simulation: grand canonical simulations with finite-size scaling.\cite{wilding1997critical} Neural DFT: Robitschko \emph{et al.};\cite{robitschko2025learning} their $T_\lambda^*$ is from a fit of the liquid--liquid binodal (direct evaluation about $3\%$ higher). $^a$Read off figures: Fig.~4 of Ref.~\onlinecite{robitschko2025learning}; $\lambda$-line points in Fig.~8 of Ref.~\onlinecite{wilding1997critical}, interpolated to $\rho^* = 0.663$.}
\begin{tabular}{lccc}
 & this work & simulation & neural DFT \\ \hline
 $T_c^*$                       & 1.062(1) & 1.024(2)          & --               \\
 $\rho_c^*$                      & 0.294(5) & 0.327(2)          & --               \\
 $T_\mathrm{CEP}^*$            & 0.980(4) & 0.958(2)          & 0.98$^a$         \\
 $\rho_\mathrm{CEP}^*$           & 0.519(4) & 0.587(5)          & $\approx 0.54^a$ \\
 $T_\lambda^*(\rho^* = 0.663)$   & 1.14(3)  & $\approx 1.07^a$  & 1.120            \\
\end{tabular}
\end{table}

\paragraph*{Phase diagram at equal composition.} Because the two species are symmetric, all coexisting phases at overall composition $x = 1/2$ have equal chemical potentials of the two species, and the coexistence reduces to a common tangent construction in the total density (Sec.~\ref{sec:hull}). Figure~\ref{fig:mix_phase} shows the resulting phase diagram, and Table~\ref{tab:points} its characteristic points. The model reproduces the topology of the phase diagram, with a mixed branch of liquid--gas coexistence above the CEP, a demixed branch with three-phase coexistence below it, the kink of the liquid binodal at the CEP and the $\lambda$ line above it. Below the CEP, the coexisting gas and demixed-liquid densities agree with both references to within about $0.01$ in density. The liquid--gas critical point of the model lies $1.4\%$ below the critical point of the same box from molecular dynamics, $T_c^* = 1.077(3)$, and both lie about $4$--$5\%$ above the bulk value from simulation (Table~\ref{tab:points}), the same finite-size shift as for the one-component fluid. The CEP of the model coincides with that of the neural density functional and lies at higher temperature and lower density than the CEP from simulation. The same holds for the $\lambda$ line, whose temperature at $\rho^* = 0.663$ is close to that of the neural density functional and above the simulation value. At fixed temperature, both our $\lambda$ line and that of the neural density functional lie at lower density than the simulation results, an offset \citet{robitschko2025learning} also report. Since the CEP is the end point of the $\lambda$ line on the liquid binodal, this offset also moves the CEP. Whether it reflects the different box sizes (our $6\sigma$ box versus $7.5$--$12.5\sigma$ with finite-size scaling) or a common error of both learned models, we cannot decide without a same-box reference for the $\lambda$ line.

\begin{figure}[t]
  \includegraphics[width=8.5cm]{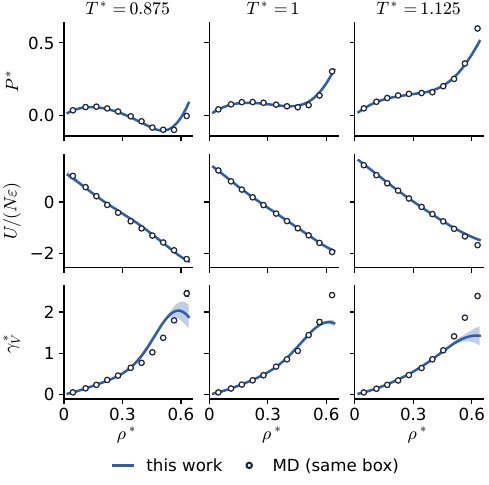}
  \caption{\label{fig:mix_observables}
  Pressure, internal energy and thermal pressure coefficient of the symmetric binary mixture at equal composition along three isotherms, obtained by automatic differentiation of the learned free energy (lines), compared with molecular dynamics in the same box (circles), within the density range covered by the free-energy dataset. Shaded bands: $\pm 1$ standard deviation over the five ensemble members.}
\end{figure}

\paragraph*{Full phase diagram.} Since the model provides $f(\rho_1, \rho_2, T)$ everywhere in the sampled region, the phase diagram is not restricted to $x = 1/2$. Figure~\ref{fig:mix_3d}(a) shows the coexistence regions in the space of total density, composition and temperature, obtained from the lower convex hull of the free energy at each temperature (Sec.~\ref{sec:hull}). In the plane of the partial densities, tie lines are straight and three-phase coexistence appears as a flat triangle of the hull (Fig.~\ref{fig:mix_3d}b--d): below the CEP, the gas coexists with two demixed liquids. Between the CEP and the liquid--gas critical point, liquid--gas coexistence and demixing are separate. 

\paragraph*{Equation of state.} Pressure and internal energy from the fitted model agree with molecular dynamics in the same box along three isotherms at $x = 1/2$ (Fig.~\ref{fig:mix_observables}), including the van der Waals-like loop of the pressure inside the liquid--gas coexistence region of the box at $T^* = 0.875$. The thermal pressure coefficient agrees up to $\rho^* \approx 0.45$ and deviates at higher densities, by up to about $40\%$ at the highest density and temperature. The deviation sets in where the molecular-dynamics values rise steeply toward the $\lambda$ line. We attribute this to the resolution of the free-energy data: the mixture dataset spans one more dimension, the composition, but contains only about three times as many state points as that of the one-component fluid, so that it is considerably sparser along each axis. Together with the statistical noise of the individual estimates, this does not suffice to resolve the steep rise of $\gamma_V$ toward the $\lambda$ line in the mixed second derivative $\partial^2 f/\partial\rho\,\partial T$.

%% =====================================================================================================================
\section{Discussion and conclusions}
\label{sec:discussion}
We have shown that equilibrium simulations at a few state points of one temperature are sufficient to obtain free energies, thermodynamic observables and phase diagrams over a wide range of densities, temperatures and compositions.
An energy-based diffusion model defines a path from the ideal gas to the target system, thermodynamic integration along this path with Metropolis-adjusted correctors and endpoint perturbation turns it into free energies, and a smooth regression of these gives equations of state and phase diagrams. For the Lennard-Jones fluid, the free energies agree with exact thermodynamic integration in the same box to about $0.01\varepsilon$ per particle above and below the training temperature, and the derived observables, the binodal and the critical point of the box follow from data at a single temperature. For the symmetric binary mixture, whose critical point, critical end point and three-phase coexistence lie below the training temperature and at a composition not contained in the training data, the same model yields the full phase diagram, including the critical end point, the $\lambda$ line and three-phase coexistence.

Errors of the model and the distance to the training temperature lead to an equilibration lag along the path, which decreases with the number of corrector steps.

Neither the classical reference calculations nor the proposed method were optimized for speed; their cost per state point is of the same order of magnitude. For a cheap pair potential such as Lennard-Jones we therefore do not expect a speed advantage per state point. The potential advantages of the model are the following. First, along the diffusion path only the network is evaluated, and the target energy enters only through the endpoint perturbation, which requires orders of magnitude fewer energy evaluations than sampling the target system along an entire integration path. We therefore expect the approach to pay off for expensive energy functions, such as machine-learned interatomic potentials or \emph{ab initio} energies,\cite{jinnouchi2020making, grabowski2009ab} provided many state points are queried compared with those needed to generate the training data. Second, the integration path is learned. Classical TI relies on handcrafted soft-core paths,\cite{beutler1994avoiding} which assume a decomposition into pair interactions and require dedicated references for, e.g., electrostatics or crystalline phases.\cite{frenkel1984new} Such a decomposition does not exist for many-body potentials, whereas the diffusion path connects the ideal gas to an arbitrary target energy.

All results refer to the finite box of the training data, whose free energy is analytic. Bulk critical properties would require several box sizes and finite-size scaling. The endpoint perturbation needs sufficient overlap between model and target, and the regression is least constrained for mixed second derivatives and unreliable outside the sampled region. Natural next steps are an error-aware regression, asymmetric mixtures, several box sizes, and more complex systems such as molecular fluids, machine-learned interatomic potentials and solid phases.

\begin{acknowledgments}
We thank Luis Itza Vazquez-Salazar and Sander Hummerich for valuable feedback on the manuscript.
This work was funded by the Deutsche Forschungsgemeinschaft (DFG, German Research Foundation) -- Project number 554514035. The authors acknowledge support by the state of Baden-Württemberg through bwHPC and the German Research Foundation (DFG) through grant INST 35/1597-1 FUGG.
\end{acknowledgments}

\section*{Author declarations}
\subsection*{Conflict of interest}
The authors have no conflicts to disclose.

\subsection*{Use of AI tools}
Claude Opus 5.5 (Anthropic) was used via Claude Code to assist with
language editing, consistency checks between manuscript and code, and
parts of the analysis, simulation, and plotting code. All code and results
were reviewed by the authors.

\subsection*{Author contributions}
\textbf{Gerrit Gerhartz}: Conceptualization (equal); Data curation (lead); Formal analysis (lead); Investigation (equal); Methodology (lead); Project administration (equal); Resources (equal); Software (lead); Validation (lead); Visualization (lead); Writing -- original draft (lead); Writing -- review \& editing (lead). \textbf{Tristan Bereau}: Conceptualization (equal); Formal analysis (supporting); Funding acquisition (lead); Investigation (equal); Methodology (supporting); Project administration (equal); Resources (equal); Supervision (lead); Validation (supporting); Visualization (supporting); Writing -- original draft (supporting); Writing -- review \& editing (supporting).

\section*{Data availability}
The data that support the findings of this study are openly available in Zenodo at \url{https://doi.org/10.5281/zenodo.25088819}, reference number \onlinecite{gerhartz2026zenodo}.
The archive contains the code to reproduce the results, the trained diffusion models, the free-energy datasets, the fitted free-energy surfaces and the results of the reference simulations; the code is also available on GitHub at \url{https://github.com/BereauLab/diffusion-free-energy}.

\appendix

\section{HOOMD reference protocol}
\label{app:hoomd}

All reference simulations use the truncated potential and the $6\sigma$ box of the training data, so finite-size effects are the same as for the model; they were run with HOOMD-blue.\cite{anderson2020hoomd}

\paragraph*{Free energies.}
$F_\mathrm{ex}$ is obtained by TI from the ideal gas ($\lambda = 0$) to the truncated potential ($\lambda = 1$) along a Beutler-type soft-core path\cite{beutler1994avoiding} $u_\lambda(r) = 4\varepsilon\lambda\,[s^{-2} - s^{-1}]$, $s = \alpha(1-\lambda) + (r/\sigma)^6$, $\alpha = 0.5$, on 129 equally spaced values of $\lambda$. At each $\lambda$ we sample with hybrid Monte Carlo,\cite{duane1987hybrid} i.e., short MD segments accepted with the exact truncated energy, so the sampled distribution does not depend on the time step.

\paragraph*{Observables.}
$P$, $U$ and $\gamma_V$ come from canonical MD in the same box (MTTK Nos\'e--Hoover thermostat,\cite{martyna1996explicit} $\Delta t \approx 0.0013\,\sigma\sqrt{m/\varepsilon}$, $10^5$ equilibration and $4\times10^5$ production steps, errors from 20 blocks), with $\gamma_V$ from energy--virial fluctuations. Because the potential is truncated without a shift, the thermodynamic pressure $-\partial F/\partial V$ contains an impulsive contribution from the jump at $r_c$, which we add to the virial pressure, $\Delta P_\mathrm{imp} = \tfrac{2\pi}{3} r_c^3\, k_B T \sum_{ab}\rho_a\rho_b\, g_{ab}(r_c^-)\,[e^{u_{ab}(r_c)/k_B T} - 1]$.

\paragraph*{Critical point of the box.}
Since $\partial^2 f/\partial\rho^2 = \rho^{-1}\partial P/\partial\rho$ holds in a finite periodic box, $T_c$ of the box is the highest temperature at which an isotherm $P(\rho)$ still has a region of negative slope, the same criterion as for the model. We fit a polynomial surface $P(\rho, T)$ to isotherms near $T_c$ (with $f_\mathrm{tail}$ added, as for the model). The uncertainty combines a bootstrap over the pressure errors with the spread over fit windows and polynomial degrees.

\section{Network architecture}
\label{app:arch}
$E_\theta$ is a message-passing network with scalar and vector features, similar to PaiNN.\cite{schutt2021equivariant} Each particle carries scalar features $s_i \in \mathbb{R}^F$ and vector features $\mathbf{V}_i \in \mathbb{R}^{3\times F}$, and each edge scalar features $e_{ij}$ and vector features $\mathbf{W}_{ij}$, with $F = 32$ channels. Edges connect all pairs within $r_\mathrm{nn} = 2\sigma$ (minimum-image vectors $\mathbf{r}_{ij}$, $r_{ij} = |\mathbf{r}_{ij}|$), including self-loops. The features are initialized as
\begin{align}
  s_i &= \mathbf{w}_t\, t + \mathbf{b} + \boldsymbol{\eta}_{s_i}, &
  \mathbf{V}_i &= 0, \nonumber\\
  e_{ij} &= A\, \boldsymbol{\phi}(r_{ij}), &
  \mathbf{W}_{ij} &= \mathbf{r}_{ij}\, \mathbf{a}^\top,
\end{align}
where $\boldsymbol{\eta}_{s}$ is a learned embedding of the species (mixture only) and $\boldsymbol{\phi}$ are 16 radial basis functions $\sqrt{2/r_\mathrm{nn}}\,\sin(\omega_k r/r_\mathrm{nn})$ with learnable frequencies initialized at $\omega_k = k\pi$, multiplied by the envelope $\tfrac12[1 + \cos(\pi r/r_\mathrm{nn})]$, similar to DimeNet.\cite{gasteiger2020directional} Each of the three layers computes
\begin{align}
  \mathbf{W}'_{ij} &= [\mathbf{V}_i, \mathbf{V}_j, \mathbf{W}_{ij}]\, B, \nonumber\\
  e'_{ij} &= \mathrm{Lin}\big([s_i, s_j, e_{ij}, \|\mathbf{W}'_{ij}\|^2]\big), \nonumber\\
  (\boldsymbol{\alpha}_{ij}, \boldsymbol{\beta}_{ij}) &= \mathrm{MLP}(e'_{ij}), \nonumber\\
  m_i &= \sum_j f_\mathrm{c}(r_{ij})\, \mathrm{Lin}\big([e'_{ij}, s_j] \odot \boldsymbol{\beta}_{ij}\big), \nonumber\\
  \mathbf{M}_i &= \sum_j f_\mathrm{c}(r_{ij})\, \big([\mathbf{W}'_{ij}, \mathbf{V}_j] \odot \boldsymbol{\alpha}_{ij}\big)\, C,
\end{align}
and updates all features residually, $s_i \leftarrow s_i + \mathrm{MLP}(m_i)$, $\mathbf{V}_i \leftarrow \mathbf{V}_i + \mathbf{M}_i$, $e_{ij} \leftarrow e_{ij} + \mathrm{Lin}(e'_{ij})$, $\mathbf{W}_{ij} \leftarrow \mathbf{W}_{ij} + \mathbf{W}'_{ij}$. Here $[\cdot]$ denotes concatenation along the channels, $\|\cdot\|^2$ is taken per channel, the matrices $B$ and $C$ act on the channel index only (no bias), and $f_\mathrm{c}(r) = \tfrac12[\cos(\pi r^2/r_\mathrm{nn}^2) + 1]$ switches messages off smoothly at $r_\mathrm{nn}$. All MLPs have one hidden layer of 128 units with SiLU activations. Vector features are only combined linearly over channels and scaled by invariant gates, and they enter the scalars only through their norms, so the $s_i$ are invariant under translations, rotations and permutations of identical particles. The energy is the sum over particles and channels of the final scalar features,
\begin{equation}
  E_\theta = \sum_i \sum_{c=1}^{F} s_{i,c},
\end{equation}
and it applies to any $N$. The network has about $1.7\times10^5$ parameters. The gauge network $g_\phi$ (Sec.~\ref{sec:diffusion}) is an MLP with three hidden layers of 64 units (SiLU) on $(t, N/216)$, and additionally the composition for the mixture, with a zero-initialized output layer.

\section{Hyperparameters}
\label{app:hyper}
Table~\ref{tab:hyper} lists the hyperparameters of the diffusion model, the gauge fit, the sampling and the free-energy surface. The training configurations were generated by Metropolis Monte Carlo with single-particle Gaussian displacements (one chain per state point, 4000 sweeps of burn-in, one configuration stored per sweep).

\begin{table}
\caption{\label{tab:hyper} Hyperparameters of the LJ fluid and the mixture (identical unless stated). Lengths in units of the box length $L = 6\sigma$.}
\begin{ruledtabular}
\begin{tabular}{@{}ll@{}}
\multicolumn{2}{@{}l}{\emph{Diffusion model}} \\
training data & \hypercell{$T_0^* = 1.25$; $N = 40, 80, \dots, 200$; mixture: $x = 0.2, 0.4, 0.6, 0.8$} \\
configurations & \hypercell{$30\,000$ (LJ), $20\,000$ (mixture) per state point; 2000 for testing} \\
noise & \hypercell{$\sigma_\mathrm{min} = 10^{-3}L$, $\sigma_\mathrm{max} = 0.5L$, $t \sim \mathcal{U}(0,1)$} \\
optimization & \hypercell{AdamW, lr $10^{-3}$, weight decay $10^{-4}$; cosine schedule, 40 epochs; gradient clipping 0.5} \\
batch size & \hypercell{16 (LJ), 64 (mixture)} \\[2pt]
\multicolumn{2}{@{}l}{\emph{Gauge fit}} \\
targets & \hypercell{$10^6$ noised training configurations} \\
optimization & \hypercell{$5\times10^5$ steps, batch size 4096, lr $10^{-3} \to 10^{-5}$ (cosine)} \\[2pt]
\multicolumn{2}{@{}l}{\emph{Sampling}} \\
steps $K \times M$ & \hypercell{$50 \times 40$; 64 trajectories per state point} \\
GHMC & \hypercell{$\alpha = 0.9$, $a^\ast = 0.85$, gain $\kappa/2 =$ $0.04$, $h \le 0.084$ (box units)} \\
$\Delta F_1$ & \hypercell{256 uniform configurations} \\[2pt]
\multicolumn{2}{@{}l}{\emph{Free-energy surface}} \\
ensemble & \hypercell{5 MLPs, 3 hidden layers of 30 units, GELU} \\
training points & \hypercell{4096 (LJ), $12\,288$ (mixture)} \\
optimization & \hypercell{AdamW, lr $10^{-3}$, weight decay $10^{-2}$, $\times 0.9$ every $10^4$ epochs; $10^5$ full-batch epochs, best validation epoch} \\
Huber threshold & \hypercell{$\delta = 0.0375\,\varepsilon\sigma^{-3}$} \\
smoothness penalty & \hypercell{weight $10^{-8}$, 1024 points, step $2\%$ of the input range} \\
\end{tabular}
\end{ruledtabular}
\end{table}

\bibliography{paper}

\end{document}